\documentclass[12pt]{article}
\usepackage{amsmath,amssymb}
\usepackage{multirow}
\usepackage{multicol}
\usepackage[usenames,dvipsnames]{xcolor}
\definecolor{light}{rgb}{0.5, 0.5, 0.5}

\usepackage[a4paper, margin=1in]{geometry}
\usepackage{mathtools}
\usepackage[colorlinks,
            linkcolor=black,
            filecolor=black,
            anchorcolor=black,
            citecolor=black,
            urlcolor=black]{hyperref}
\usepackage[round,authoryear]{natbib}
\bibpunct{(}{)}{;}{a}{,}{,}
\usepackage{amsthm}
\usepackage{needspace}
\usepackage{aliascnt}
\usepackage{mathrsfs}
\newtheorem{theorem}{Theorem}[section]
\newaliascnt{lemma}{theorem}

\aliascntresetthe{lemma}
\newaliascnt{proposition}{theorem}
\newtheorem{proposition}[proposition]{Proposition}
\aliascntresetthe{proposition}
\newaliascnt{corollary}{theorem}
\newtheorem{corollary}[corollary]{Corollary}
\aliascntresetthe{corollary}
\newtheorem{condition}{Condition}
\newtheorem{remark}{Remark}
\usepackage{xcolor}
\usepackage{graphicx}
\usepackage{algorithm}
\usepackage{algpseudocode}
\usepackage{caption}
\usepackage{scalerel,stackengine}
\usepackage{blindtext}
\usepackage{authblk}
\usepackage{enumitem}
\usepackage{ulem}
\usepackage{booktabs}
\usepackage{lscape}
\usepackage{adjustbox}
\usepackage{longtable}
\usepackage{rotating}
\usepackage[nameinlink,noabbrev]{cleveref}
\crefname{theorem}{Theorem}{Theorems}
\Crefname{theorem}{Theorem}{Theorems}
\crefname{lemma}{Lemma}{Lemmas}
\Crefname{lemma}{Lemma}{Lemmas}
\crefname{proposition}{Proposition}{Propositions}
\Crefname{proposition}{Proposition}{Propositions}
\crefname{corollary}{Corollary}{Corollaries}
\Crefname{corollary}{Corollary}{Corollaries}
\crefname{condition}{Condition}{Conditions}
\Crefname{condition}{Condition}{Conditions}
\crefname{remark}{Remark}{Remarks}
\Crefname{remark}{Remark}{Remarks}
\crefname{algorithm}{Algorithm}{Algorithms}
\Crefname{algorithm}{Algorithm}{Algorithms}
\crefname{equation}{Equation}{Equations}
\Crefname{equation}{Equation}{Equations}
\crefname{section}{Section}{Sections}
\Crefname{section}{Section}{Sections}

\def\trans{^{\scriptscriptstyle \sf T}}

\DeclarePairedDelimiterX\Basics[1](){ #1}

\stackMath
\allowdisplaybreaks

\newcommand{\R}{\mathbb R}
\newcommand{\E}{\mathbb E}
\newcommand{\Pp}{\mathbb P}
\newcommand{\1}{\mathbb{I}}
\newcommand{\cA}{\mathcal A}

\newcommand{\cG}{\mathcal G}
\newcommand{\cH}{\mathcal H}

\newcommand{\cS}{\mathcal S}

\newcommand{\norm}[1]{\left\lVert #1 \right\rVert}

\newcommand{\Cov}{\operatorname{Cov}}
\newcommand{\Var}{\operatorname{Var}}
\newcommand{\Corr}{\operatorname{Corr}}

\newcommand{\op}{\mathrm{op}}
\newcommand{\st}{\mathrm{STAIR}}

\title{{\LARGE \bf STAIR: Multiple Testing via Screening, Transferring, and Aggregating Inverse Regression Estimators}}
\author{Jiachen Sun and Yin Xia}
\affil{Department of Statistics and Data Science, Fudan University}
\date{}

\begin{document}
\setlength{\abovedisplayskip}{3pt}
\setlength{\belowdisplayskip}{3pt}
\maketitle{}
\def\spacingset#1{\renewcommand{\baselinestretch}%
{#1}\small\normalsize} \spacingset{1.2}

\begin{abstract}
We study transfer learning for multiple testing of regression coefficients in high-dimensional linear models.
By incorporating additional samples from related source domains, transfer learning may improve power in the target domain, but differences in regression coefficients across domains can change the null distributions of the test statistics.
To address this challenge, we propose STAIR, a procedure for controlling the false discovery rate (FDR) by Screening, Transferring, and Aggregating Inverse Regression estimators.
The method constructs bias-corrected test statistics from covariances between the residuals of the original and inverse regressions to enable valid inference.
For each coordinate, it selects source domains and combines their estimators with the target estimator.
This inverse regression construction facilitates the analysis of correlations among the test statistics and helps establish FDR control.
We show that power improves when the selected source coefficients are close to the target coefficients and aggregation sufficiently reduces the standard error.
Finally, we conduct simulations to verify the theoretical results, and apply the procedure to gene expression data from multiple cancer types.
\end{abstract}

\noindent\textbf{Keywords:} high-dimensional linear model; inverse regression; multiple testing; source screening; transfer learning.

\newpage
\spacingset{1.81}

\section{Introduction}
Multiple testing is an important topic in statistical inference.
In linear regression, this involves testing the target coefficients \(\boldsymbol{\beta}^{(0)}\in\R^p\) simultaneously:
\[
  H_{0j}:\beta_j^{(0)}=0
  \quad\text{versus}\quad
  H_{1j}:\beta_j^{(0)}\neq0,
  \quad \text{for }j=1,\ldots,p.
\]
The goal in this setting is to discover as many nonzero coefficients as possible while controlling the FDR at a prespecified level.

Two common classes of methods address this problem by calibrating the rejection rule in different ways.
The first class uses approximate null distributions of test statistics to determine rejection thresholds based on BH-type procedures \citep{benjamini1995controlling}.
Methods in this class use different strategies to construct test statistics and characterize their null distributions.
For example, \citet{meinshausen2009pvalues} and \citet{lan2016testing} use variable screening to reduce dimensionality and obtain \(p\)-values that are asymptotically superuniform under the null.
\citet{liu2014hypothesis} construct test statistics based on inverse regression and establish their asymptotic normality.
\citet{javanmard2019fdr} and \citet{jeng2019ranking} obtain approximate Gaussian null distributions by standardizing the coordinates of the debiased Lasso estimator.
The second class exploits symmetry under the null to set the rejection threshold.
For a candidate threshold \(t>0\), these methods count the test statistics below \(-t\) to estimate how many hypotheses with test statistics above \(t\) are true nulls.
Examples include knockoff methods \citep{barber2019knockoffs,candes2018knockoffs} and approaches based on mirror statistics \citep{xing2023mirrors,dai2023splitting,dai2023scalefree}.

Although both classes of methods can control FDR under suitable conditions, their power is usually limited by the relatively small sample sizes in high-dimensional settings.
Transfer learning offers a way to address this limitation by incorporating additional samples from source domains related to the target, potentially improving the accuracy of estimation and inference.
For generalized linear models, \citet{tian2023transferglm} and \citet{li2024transferglm} construct confidence intervals that yield asymptotically valid tests of whether a given target coefficient is zero.
Extending such inference to simultaneous testing raises the further question of how to use source information while controlling the FDR across all target coefficients.
A key challenge is that, although additional source samples can improve power, they can also change the null distributions of the test statistics and the correlations among them.
These distributional and dependence properties require careful analysis for FDR control, particularly for methods based on BH-type procedures.

Recent studies have addressed these challenges.
\citet{li2022knockoffs} adapt the knockoff filter to incorporate source information, and \citet{zhu2026knowledge} apply the \texttt{\(e\)-BH} procedure to test regression coefficients in sparse partially linear models.
Our study extends the class of methods based on approximate null distributions, thereby complementing existing work on multiple testing in high-dimensional linear regression under transfer learning.
Specifically, we develop an alternative approach by extending the inverse regression method \citep{liu2014hypothesis}.
Under the null, this construction relates the correlations among the leading terms of the test statistics to the precision matrix of the covariates.
This relationship provides a useful basis for dependence analysis in many complex settings.
For example, \citet{xia2018twosample} extend this approach to two-sample tests for high-dimensional linear models.
This approach has also been used for joint testing on multivariate regression \citep{xia2018joint} and multiple testing on instrumental variables models \citep{lu2022hypothesis} in high dimensions.
Motivated by this perspective, we use inverse regression to test the target coefficients simultaneously in this setting.

\subsection{Our contributions}

We propose STAIR, a method based on Screening, Transferring, and Aggregating Inverse Regression estimators.
To construct the test statistics, we first isolate the estimation error for each coefficient, even when the covariates are correlated.
This separation relies on the orthogonality of the inverse regression residual to the other covariates and provides an explicit bias correction for the initial estimator.
When source information is incorporated, a nonzero source coefficient can lead to negative transfer and raise the FDR above the desired level if the corresponding target coefficient is zero.
To avoid this problem, we develop a source screening rule based on the normal tail approximation for the estimators after bias correction.
We then aggregate estimators from the selected sources with the target estimator.
We show that the aggregated statistic for each null coefficient is asymptotically standard normal and establish FDR control.
Our analysis also gives conditions for the false discovery proportion (FDP) to concentrate and shows when transfer learning can improve power relative to using target data alone.

Our contributions to transfer learning for multiple testing are as follows.
First, in transfer learning for estimation, common approaches define a single set of informative sources by comparing source and target regression coefficients across all coordinates \citep[e.g.,][]{li2022transfer}.
Here, we instead select sources separately for each target coefficient.
This choice is tailored to multiple testing because each hypothesis concerns a single coefficient and a source domain may be informative for only some of the tests.
Second, we build on the inverse regression approach of \citet{liu2014hypothesis} to derive a sharper uniform bound on the relative error of the normal tail approximation for the aggregated null statistics.
This bound allows STAIR to control the FDR asymptotically for exponentially many tests under a weaker sample size requirement.
Third, in the special case where the response and covariates in the target domain are jointly Gaussian, a coefficient is zero if and only if the response and the corresponding covariate are conditionally independent.
In their work on transfer learning for Gaussian graphical models, \citet{li2022ggmtransfer} establish FDR control for a broader family of pairwise conditional independence tests, including pairs of covariates.
In contrast, we consider only the \(p\) tests involving the target response and establish corresponding guarantees beyond the jointly Gaussian setting.
Finally, we quantify the potential power gain and compare STAIR with two existing methods that also apply in our setting.
In simulations, STAIR has higher empirical power than the procedures of \citet{li2022knockoffs} using knockoffs and \citet{zhu2026knowledge} using \texttt{\(e\)-BH}.
In addition to this power comparison, we complement the FDR guarantees in these two studies by showing that, when sufficiently many target signals remain strong after aggregation, the FDP concentrates around the nominal level times the proportion of true null hypotheses.

\subsection{Outline of the paper}

The rest of this article is organized as follows.
Section~\ref{sec.method} presents the problem formulation and introduces the proposed STAIR procedure.
Section~\ref{sec.theory} states the required conditions, establishes asymptotic normality and FDR control, and characterizes the power gains from transfer learning.
Section~\ref{sec.simulation} evaluates the numerical performance of the proposed method and compares it with existing methods.
Section~\ref{sec.application} presents an analysis of gene expression data for lung adenocarcinoma from The Cancer Genome Atlas.
Additional theoretical results, implementation details, and technical lemmas and proofs are collected in the supplementary material.

\subsection{Notation}

For a vector \(\boldsymbol{u}\), \(\boldsymbol{u}_{-j}\) denotes the vector obtained by removing its \(j\)th component, and \(\boldsymbol{e}_j\) has one in position \(j\) and zeros elsewhere.
The norms \(\norm{\boldsymbol{u}}_1\), \(\norm{\boldsymbol{u}}_2\), and \(\norm{\boldsymbol{u}}_\infty\) denote its sum of absolute entries, Euclidean norm, and maximum absolute entry, respectively.
For matrices, \(\norm{\boldsymbol{B}}_{\op}\) is the spectral norm, while \(\lambda_{\min}(\boldsymbol{B})\) and \(\lambda_{\max}(\boldsymbol{B})\) are the minimal and maximal eigenvalues when \(\boldsymbol{B}\) is symmetric.
If \(\boldsymbol{B}\) is positive definite, we write \(\norm{\boldsymbol{u}}_{\boldsymbol{B}}=({\boldsymbol{u}}\trans\boldsymbol{B}\boldsymbol{u})^{1/2}\).
For a finite set \(S\) and an event \(A\), \(|S|\) and \(\1\{A\}\) denote cardinality and the indicator, respectively.
We write \(a\vee b=\max\{a,b\}\) and \(a\wedge b=\min\{a,b\}\).
For random variables with finite second moments, orthogonality means \(\E(UV)=0\), or \(\E(U\boldsymbol{V})=\boldsymbol{0}\) when the second argument is a vector.
We write \(\Phi\) for the standard normal distribution function and measure tail behavior by the Orlicz norm \(\norm{U}_{\psi_r}=\inf\{t>0:\E\exp\{(|U|/t)^r\}\le2\}\), for \(r\in\{1,2\}\).
For asymptotic orders, \(a_n=o(b_n)\) means \(a_n/b_n\to0\), \(a_n\gg b_n\) means \(b_n=o(a_n)\), and \(a_n\asymp b_n\) means that the ratio is bounded above and away from zero.
Constants \(c,C>0\) may vary from place to place.

\section{Methodology}\label{sec.method}

In this section, we first formulate the problem of using source data to test the target regression coefficients simultaneously.
We then use inverse regression to derive a bias correction for the initial coefficient estimators in each domain.
Next, for a fixed set of sources, we examine how aggregation affects the null distribution of the test statistic when source and target coefficients differ.
This analysis motivates our rule for screening sources separately for each coordinate.
Finally, we construct the STAIR test statistics and use the estimated FDP to choose a rejection threshold for FDR control.

\subsection{Problem formulation}

We index the target domain by \(0\) and source domains by \(\cA=\{1,\ldots,M\}\).
Let \(\cG=\{0\}\cup\cA\) denote the set of all domain indices.
Samples from different domains are independent.
For each \(g\in\cG\), we observe \(n^{(g)}\) independent realizations of \((Y^{(g)},\boldsymbol{X}^{(g)})\), where \(Y^{(g)}\in\R\) is the response and \(\boldsymbol{X}^{(g)}\in\R^p\) is the covariate vector.
We assume the linear model
\begin{equation}\label{eq.model}
  Y^{(g)}={\boldsymbol{X}^{(g)}}\trans\boldsymbol{\beta}^{(g)}+\epsilon^{(g)},
\end{equation}
where \( \E\boldsymbol{X}^{(g)}=\boldsymbol{0} \), \(\E\epsilon^{(g)}=0\), and \(\epsilon^{(g)}\) is independent of \(\boldsymbol{X}^{(g)}\).
Denote the error variance by \(\sigma_{\epsilon}^{2,(g)}=\Var(\epsilon^{(g)})>0\) and the positive definite covariance and precision matrices by
\[
  \boldsymbol{\Sigma}^{(g)}=\E(\boldsymbol{X}^{(g)}{\boldsymbol{X}^{(g)}}\trans)
  \quad \text{and}\quad
  \boldsymbol{\Omega}^{(g)}=(\boldsymbol{\Sigma}^{(g)})^{-1}=(\omega_{j\ell}^{(g)})_{j,\ell=1}^p.
\]
The parameter of interest is the target coefficient vector \(\boldsymbol{\beta}^{(0)}\).
Let \(\cH_0=\{j:\beta_j^{(0)}=0\}\), \(p_0=|\cH_0|\), and \(\cH_1=\{1,\ldots,p\}\setminus\cH_0\).
For a rejection set \(\widehat{R}\subseteq\{1,\ldots,p\}\), define the FDP and FDR by
\[
  \operatorname{FDP}(\widehat{R})
  =\frac{|\widehat{R}\cap\cH_0|}{|\widehat{R}|\vee1}
  \quad \text{and} \quad
  \operatorname{FDR}(\widehat{R})
  =\E\bigl(\operatorname{FDP}(\widehat{R})\bigr).
\]
Our goal is to use source data to test the null hypotheses \(H_{0j}:\beta_j^{(0)}=0\) simultaneously for \(j=1,\ldots,p\) while controlling the FDR at a prespecified level \(\alpha\in(0,1)\).

\subsection{Coefficient estimation by inverse regression}
To test the null \(H_{0j}\), we aggregate estimators of \(\beta_j^{(g)}\) from the target and selected source domains.
However, for many commonly used estimators in high-dimensional regression, the bias may be comparable to the standard error, which can affect the validity of hypothesis tests.
One difficulty in correcting this bias is isolating the estimation error for a single coefficient when the covariates are correlated.
Specifically, for a fixed initial coefficient vector \(\boldsymbol b\in\R^p\), define the residual \(e^{(g)}(\boldsymbol b)=Y^{(g)}-{\boldsymbol X^{(g)}}\trans\boldsymbol b\).
Since \(\boldsymbol\beta^{(g)}\) is unknown, we seek to recover the error in \(b_j\) from the observable residual.
The residual satisfies
\[
  \E[X_j^{(g)}e^{(g)}(\boldsymbol b)]
  =\Sigma_{jj}^{(g)}(\beta_j^{(g)}-b_j)
  +\sum_{k\ne j}\Sigma_{jk}^{(g)}(\beta_k^{(g)}-b_k),
\]
where \(\Sigma_{jk}^{(g)}=\Cov(X_j^{(g)},X_k^{(g)})\).
To isolate \(\beta_j^{(g)}-b_j\), we therefore seek a direction that is orthogonal to each \(X_k^{(g)}\) for \(k\ne j\) and has a nonzero inner product with \(X_j^{(g)}\).
One such direction is the residual \(\eta_j^{(g)}\) from the inverse regression
\[
 X_j^{(g)}
  =
  \gamma_{j,Y}^{(g)}Y^{(g)}
  +{\boldsymbol{X}_{-j}^{(g)}}\trans\boldsymbol{\gamma}_{j,-j}^{(g)}
  +\eta_j^{(g)},
\]
where \(\boldsymbol{\gamma}_j^{(g)}=(\gamma_{j,Y}^{(g)},(\boldsymbol{\gamma}_{j,-j}^{(g)})\trans)\trans\) is the vector of inverse regression coefficients and \(\eta_j^{(g)}\) is orthogonal to \(Y^{(g)}\) and \(\boldsymbol{X}_{-j}^{(g)}\).
Define \(s_j^{(g)}=\Var(\eta_j^{(g)})\).
The following result relates the parameters of the inverse regression to those of the original linear regression.
\begin{proposition}\label{prop.identity}
For every domain \(g\) and coordinate \(j\),
\begin{equation}\label{eq.residual}
  (s_j^{(g)})^{-1}
  =
  \omega_{jj}^{(g)}+\frac{(\beta_j^{(g)})^2}{\sigma_{\epsilon}^{2,(g)}}
  \quad \text{and} \quad
  \gamma_{j,Y}^{(g)}
  =
  \frac{s_j^{(g)}\beta_j^{(g)}}{\sigma_{\epsilon}^{2,(g)}}.
\end{equation}
The inverse regression residual satisfies
\begin{equation}\label{eq.eta}
  \eta_j^{(g)}
  =
  s_j^{(g)}
  \left(
  \boldsymbol{e}_j\trans\boldsymbol{\Omega}^{(g)}\boldsymbol{X}^{(g)}
  -\frac{\beta_j^{(g)}\epsilon^{(g)}}{\sigma_{\epsilon}^{2,(g)}}
  \right).
\end{equation}
In particular, \(-\E(\epsilon^{(g)}\eta_j^{(g)})=s_j^{(g)}\beta_j^{(g)}\).
\end{proposition}

It follows from Proposition~\ref{prop.identity} that
\[
  \E[e^{(g)}(\boldsymbol b)\eta_j^{(g)}]
  =s_j^{(g)}(\beta_j^{(g)}-b_j)+\E[\epsilon^{(g)}\eta_j^{(g)}]
  =-s_j^{(g)}b_j.
\]
This identity leads to the following corollary, which gives the correction \(\beta_j^{(g)}-b_j\).
\begin{corollary}\label{cor.equation}
For every domain \(g\), coordinate \(j\), and fixed \(\boldsymbol b\in\R^p\), it holds that
\[
  \beta_j^{(g)}-b_j
  =\frac{1}{s_j^{(g)}}\E\left[
    e^{(g)}(\boldsymbol b)
    \left(\eta_j^{(g)}+\gamma_{j,Y}^{(g)}\epsilon^{(g)}\right)
  \right].
\]
\end{corollary}
\begin{remark}
In practice, the regression error \(\epsilon^{(g)}\) is unobserved, so we use the fitted residual \(e^{(g)}(\boldsymbol b)\) in the correction from Corollary~\ref{cor.equation}.
For fixed \(\boldsymbol b\), we have \(e^{(g)}(\boldsymbol b)-\epsilon^{(g)}={\boldsymbol X^{(g)}}\trans(\boldsymbol\beta^{(g)}-\boldsymbol b)\), which is orthogonal to \(\epsilon^{(g)}\) by the independence and zero-mean assumptions.
Together with Corollary~\ref{cor.equation}, this orthogonality implies
\begin{equation}\label{eq.correction}
  b_j+\frac{1}{s_j^{(g)}}\E\left[
    e^{(g)}(\boldsymbol b)\left(\eta_j^{(g)}+\gamma_{j,Y}^{(g)}e^{(g)}(\boldsymbol b)\right)
  \right]-\beta_j^{(g)}
  =\frac{\gamma_{j,Y}^{(g)}}{s_j^{(g)}}\bigl\lVert \boldsymbol b-\boldsymbol\beta^{(g)} \bigr\rVert_{\boldsymbol\Sigma^{(g)}}^2.
\end{equation}
The correction therefore eliminates the first-order error in \(b_j\), leaving a remainder proportional to the squared prediction error of the initial coefficient vector \(\boldsymbol b\).
In Section~\ref{sec.theory}, we give conditions under which the contribution of this remainder after aggregation is negligible on the scale required for the normal tail approximation in multiple testing.
\end{remark}
To implement this correction, we use initial estimators \(\widehat{\boldsymbol\beta}^{(g)}\) and \(\widehat{\boldsymbol\gamma}_j^{(g)}\) and estimate \(s_j^{(g)}\) by \(\widehat s_j^{(g)}=(n^{(g)})^{-1}\sum_{i=1}^{n^{(g)}}(\widehat\eta_{i,j}^{(g)})^2\).
Here, the fitted residuals are
\[
  \widehat{\epsilon}_i^{(g)}
  =Y_i^{(g)}-{\boldsymbol{X}_i^{(g)}}\trans\widehat{\boldsymbol{\beta}}^{(g)}
  \quad \text{and} \quad
  \widehat{\eta}_{i,j}^{(g)}
  =X_{ij}^{(g)}-
  \widehat{\gamma}_{j,Y}^{(g)}Y_i^{(g)}-
  {\boldsymbol{X}_{i,-j}^{(g)}}\trans\widehat{\boldsymbol{\gamma}}_{j,-j}^{(g)}.
\]
By Corollary~\ref{cor.equation}, we estimate \(\beta_j^{(g)}\) by
\begin{equation}\label{eq.estimator}
  \widehat\vartheta_j^{(g)}
  =\widehat\beta_j^{(g)}
  +\frac{1}{n^{(g)}\widehat s_j^{(g)}}
  \sum_{i=1}^{n^{(g)}}\widehat\epsilon_i^{(g)}
  \left(\widehat\eta_{i,j}^{(g)}+\widehat\gamma_{j,Y}^{(g)}\widehat\epsilon_i^{(g)}\right).
\end{equation}

\subsection{Aggregation across domains}

We next study when transfer learning can improve inference on \(\beta_j^{(0)}\) by aggregating the target estimator in \eqref{eq.estimator} with those from a fixed subset \(\cS_j\subseteq\cA\) of source domains.
Write \(\cG_j=\{0\}\cup\cS_j\) for the set of domains included in the aggregation and \(N_j(\cS_j)=\sum_{g\in\cG_j}n^{(g)}\) for their total sample size.
Define the aggregated estimator as
\[
  \widehat\vartheta_j(\cS_j)
  =\frac1{N_j(\cS_j)}
  \sum_{g\in\cG_j}
  n^{(g)}\widehat\vartheta_j^{(g)}.
\]
This estimator targets the corresponding weighted average of the regression coefficients,
\[
  \bar\beta_j(\cS_j)
  =\frac1{N_j(\cS_j)}
  \sum_{g\in\cG_j}n^{(g)}\beta_j^{(g)}.
\]
By Proposition~\ref{prop.expansion}, the leading error in \(\widehat\vartheta_j(\cS_j)-\bar\beta_j(\cS_j)\) has standard deviation of order \(N_j(\cS_j)^{-1/2}\), compared with \((n^{(0)})^{-1/2}\) when only the target sample is used.
Transfer learning may therefore reduce stochastic error.
However, the aggregated estimator targets \(\bar\beta_j(\cS_j)\), which may differ from the target coefficient \(\beta_j^{(0)}\).
We denote this difference by
\[
  D_j(\cS_j)
  =\bar\beta_j(\cS_j)-\beta_j^{(0)}
  =\frac1{N_j(\cS_j)}\sum_{k\in\cS_j}
    n^{(k)}\left(\beta_j^{(k)}-\beta_j^{(0)}\right).
\]
For a target null coordinate with \(\beta_j^{(0)}=0\), this difference reduces to
\[
  D_j(\cS_j)
  =\frac1{N_j(\cS_j)}\sum_{k\in\cS_j}n^{(k)}\beta_j^{(k)}.
\]
The potential benefit of transfer therefore depends on controlling this difference.

To examine how this difference affects testing, define
\[
  \xi_{i,j}^{(g)}
  =\epsilon_i^{(g)}\boldsymbol{e}_j\trans\boldsymbol{\Omega}^{(g)}\boldsymbol{X}_i^{(g)}
  \quad \text{and} \quad
  v_j^{(g)}=\Var(\xi_{i,j}^{(g)})
  =\sigma_{\epsilon}^{2,(g)}\omega_{jj}^{(g)}.
\]
For a target null coordinate \(j\in\cH_0\), the aggregated estimator can be decomposed as
\begin{equation}\label{eq.decomp}
  \widehat\vartheta_j(\cS_j)
  =D_j(\cS_j)
  +\frac1{N_j(\cS_j)}
  \sum_{g\in\cG_j}
  \sum_{i=1}^{n^{(g)}}\xi_{i,j}^{(g)}
  +R_j(\cS_j),
\end{equation}
where the sample average is the leading term and \(R_j(\cS_j)\) collects the remainders, which we analyze in Section~\ref{sec.theory}.
The testing procedure standardizes the aggregated estimator by its estimated standard error and uses the standard normal distribution to determine the rejection threshold.
To see how the difference \(D_j(\cS_j)\) affects this calibration, first consider the population standard deviation of the leading random term, namely \(\sqrt{v_j(\cS_j)/N_j(\cS_j)}\), where
\[
  v_j(\cS_j)
  =\frac1{N_j(\cS_j)}
  \sum_{g\in\cG_j}n^{(g)}v_j^{(g)}.
\]
Dividing the leading random term in \eqref{eq.decomp} by this standard deviation gives
\[
  Z_j(\cS_j)
  =\frac1{\sqrt{N_j(\cS_j)v_j(\cS_j)}}
  \sum_{g\in\cG_j}
  \sum_{i=1}^{n^{(g)}}\xi_{i,j}^{(g)},
\]
whose distribution can be approximated by that of \(Z\sim N(0,1)\).
On this standardized scale, \(D_j(\cS_j)\) becomes
\[
  \mu_j(\cS_j)
  =\frac{\sqrt{N_j(\cS_j)}\,D_j(\cS_j)}
  {\sqrt{v_j(\cS_j)}}.
\]
The standardized difference thus shifts the reference variable from \(Z\) to \(Z+\mu_j(\cS_j)\).
At the rejection thresholds, the shift \(\mu_j(\mathcal S_j)\) must have a negligible relative effect on the null rejection probabilities.
Specifically, for a threshold \(t\ge0\), adding a scalar \(b\) to \(Z\) changes the rejection probability from \(\Pp(|Z|\ge t)\) to \(\Pp(|Z+b|\ge t)\).
For \(b=o(1)\),
\begin{equation}\label{eq.ratio}
  \frac{\Pp(|Z+b|\ge t)}{\Pp(|Z|\ge t)}
  =\frac{\exp\{tb\}+\exp\{-tb\}}{2}(1+o(1)),
\end{equation}
which tends to one when \(t|b|\to0\).
The rejection rule in Section~\ref{sec.testing} searches over thresholds \(t\in[0,t_p]\), where \(t_p\asymp\sqrt{\log p}\).
With \(b=\mu_j(\cS_j)\), the ratio in \eqref{eq.ratio} converges to one uniformly over \(j\in\cH_0\) provided that \(\sqrt{\log p}\max_{j\in\cH_0}|\mu_j(\cS_j)|\to0\).
Since Condition~\ref{cond.model}, stated in Section~\ref{sec.conditions}, bounds \(v_j(\cS_j)\) uniformly above and away from zero, this is equivalent to
\begin{equation}\label{eq.bias}
  \max_{j\in\cH_0}
  \sqrt{N_j(\cS_j)\log p}\,
  |D_j(\cS_j)|
  \rightarrow0.
\end{equation}
Thus, to ensure valid inference, the coefficient difference \(D_j(\cS_j)\) must satisfy \eqref{eq.bias}.

\subsection{Source screening}

To satisfy \eqref{eq.bias}, we select sources whose coefficients are sufficiently close to zero on target null coordinates.
For \(j\in\cH_0\), define the oracle source set
\[
  \cA_j^\star
  =
  \{k\in\cA:|\beta_j^{(k)}|\le b_N\},
\]
where \(b_N\sqrt{N\log p}=o(1)\) and \(N=\sum_{g\in\cG}n^{(g)}\).
By the definition of the oracle source set \(\cA_j^\star\), we have
\[
  \max_{j\in\cH_0}
  \sqrt{N_j^\star\log p}\,
  \left|D_j(\cA_j^\star)\right|
  \le
  b_N\sqrt{N\log p}
  \to0,
\]
where  \(N_j^\star=\sum_{g\in\cG_j^\star}n^{(g)}\) with \(\cG_j^\star=\{0\}\cup\cA_j^\star\).
Thus, \eqref{eq.bias} holds with \(\cS_j=\cA_j^\star\).
Because the oracle set \(\cA_j^\star\) depends on unknown coefficients, we select sources by their estimated coefficients.

Using \(\widehat\vartheta_j^{(k)}\) in \eqref{eq.estimator} as an estimator of \(\beta_j^{(k)}\), we define the selected source set by
\begin{equation}\label{eq.selection}
  \widehat{\cA}_j
  =\{k\in\cA:|\widehat\vartheta_j^{(k)}|\le\lambda_N\},
  \quad \text{for } j=1,\ldots,p,
\end{equation}
where \(\lambda_N>0\) is the screening threshold.
For a suitable choice of \(\lambda_N\), Proposition~\ref{prop.screening} shows that \(\widehat{\cA}_j=\cA_j^\star\) for every \(j\in\cH_0\) with probability tending to one.
On this event, the oracle bound \eqref{eq.bias} holds with \(\cS_j=\widehat{\cA}_j\).
We now construct the multiple testing procedure using these selected source sets.

\subsection{Multiple testing}\label{sec.testing}

We aggregate the target estimator \(\widehat\vartheta_j^{(0)}\) with the estimators \(\widehat\vartheta_j^{(g)}\) from the selected sources \(g\in\widehat\cA_j\) to obtain
\begin{equation}\label{eq.aggregation}
  \widehat\vartheta_j^{\st}
  =\frac1{\widehat N_j}
  \sum_{g\in\widehat{\cG}_j}
  n^{(g)}\widehat\vartheta_j^{(g)},
\end{equation}
where \(\widehat{\cG}_j=\{0\}\cup\widehat{\cA}_j\) and \(\widehat N_j=\sum_{g\in\widehat{\cG}_j}n^{(g)}\).
The correction in \eqref{eq.estimator} is the sample mean of the fitted scores \(\widehat{\xi}_{i,j}^{(g)}=\widehat{\epsilon}_i^{(g)}(\widehat{\eta}_{i,j}^{(g)}+\widehat{\gamma}_{j,Y}^{(g)}\widehat{\epsilon}_i^{(g)})/\widehat{s}_j^{(g)}\).
To estimate the standard error of \(\widehat\vartheta_j^{\st}\), we first compute the empirical variance of these scores in each domain,
\begin{equation}\label{eq.vhat}
  \widehat{v}_j^{(g)}
  =
  \frac1{n^{(g)}}\sum_{i=1}^{n^{(g)}}
  \left(
    \widehat{\xi}_{i,j}^{(g)}-
    \frac1{n^{(g)}}\sum_{\ell=1}^{n^{(g)}}
    \widehat{\xi}_{\ell,j}^{(g)}
  \right)^2.
\end{equation}
We then form the STAIR test statistic
\begin{equation}\label{eq.statistic}
  T_j
  =
  \frac{\sqrt{\widehat{N}_j}\,\widehat{\vartheta}_j^{\st}}
       {\widehat{v}_j^{1/2}},
\end{equation}
where \(\widehat{v}_j=\widehat N_j^{-1}\sum_{g\in\widehat{\cG}_j}n^{(g)}\widehat{v}_j^{(g)}\).
To complete the procedure, we determine the rejection threshold by estimating the FDP from standard normal tail probabilities.
For a threshold \(t\ge0\), we define
\[
  R(t)=\sum_{j=1}^p\1\{|T_j|\ge t\}
  \quad \text{and} \quad
  G(t)=2(1-\Phi(t)),
\]
and choose the rejection threshold by
\begin{equation}\label{eq.threshold}
  \widehat{t}
  =
  \inf\left\{
    0\le t\le t_p:
    \frac{pG(t)}{R(t)\vee1}\le\alpha
  \right\},
\end{equation}
where \(t_p=\sqrt{2\log p-2\log\log p}\) and \(\alpha\in(0,1)\).
If the set in \eqref{eq.threshold} is empty, we set \(\widehat{t}=\max\{\sqrt{2\log p},\Phi^{-1}(1-\alpha/(2p))\}\).
Algorithm~\ref{alg.stair} rejects \(H_{0j}\) when \(|T_j|\ge\widehat{t}\).

\begin{algorithm}[H]
\caption{Multiple testing with STAIR}\label{alg.stair}
\linespread{1.2}\selectfont
\noindent\textbf{Input:} Target and source samples \(\{(Y_i^{(g)},\boldsymbol{X}_i^{(g)})\}_{i=1}^{n^{(g)}}\) for \(g\in\cG\), screening threshold \(\lambda_N\), and FDR level \(\alpha\).
\begin{enumerate}[label=Step~\arabic*.,labelindent=1em,leftmargin=*,nosep,itemsep=2pt]
\item \textbf{Initial estimation:}
In each \(g\in\cG\), obtain initial estimates \(\widehat{\boldsymbol{\beta}}^{(g)}\) and \(\widehat{\boldsymbol{\gamma}}_j^{(g)}\).
\item \textbf{Coefficient correction:}
Compute \(\widehat{\vartheta}_j^{(g)}\) in each domain using \eqref{eq.estimator}.
\item \textbf{Source screening:}
Construct \(\widehat{\cA}_j\) using \eqref{eq.selection}.
\item \textbf{Aggregation and standardization:}
Aggregate the coefficient estimates by \eqref{eq.aggregation} and compute \(\widehat{v}_j^{(g)}\) by \eqref{eq.vhat} for \(g\in\widehat{\cG}_j\).
Use \(\widehat{\vartheta}_j^{\st}\) and the aggregated variance \(\widehat{v}_j\) to form \(T_j\) in \eqref{eq.statistic}.
\item \textbf{Threshold selection:}
Select the rejection threshold \(\widehat{t}\) by \eqref{eq.threshold}, with \(\widehat{t}=\max\{\sqrt{2\log p},\Phi^{-1}(1-\alpha/(2p))\}\) as a conservative threshold if the set is empty.
\end{enumerate}
\noindent\textbf{Output:} The rejection set \(\widehat{R}=\{j\in\{1,\ldots,p\}:|T_j|\ge\widehat{t}\,\}\).
\end{algorithm}

\section{Theory}\label{sec.theory}

We begin with the basic assumptions and show that screening recovers the oracle source set for each null hypothesis.
This recovery result helps justify the standard normal approximation for the aggregated test statistic.
We then use inverse regression to study dependence among the null test statistics through the covariate precision matrices.
This connection allows us to establish FDR control for STAIR and describe the large-sample behavior of the FDP.
Finally, we examine when source data make weak target signals easier to detect.

\subsection{Basic conditions}\label{sec.conditions}

We first define the inverse regression covariate vector as \(\boldsymbol{W}_j^{(g)}=(Y^{(g)},{\boldsymbol{X}_{-j}^{(g)}}\trans)\trans\), with covariance matrix \(\boldsymbol{\Sigma}_{W,j}^{(g)}=\E(\boldsymbol{W}_j^{(g)}{\boldsymbol{W}_j^{(g)}}\trans)\).
We also write \(n_{\min}=\min_{g\in\cG}n^{(g)}\) and \(\delta_n=\sqrt{\log p/n_{\min}}\), and let \(a_n,\ell_n,B_N\) be positive deterministic sequences.
All asymptotic results are understood as \(n_{\min}\to\infty\), with \(p\gg n^{(0)}\) and the number of sources \(M\) fixed.

\begin{condition}\label{cond.model}
There are constants \(c,C>0\) such that the following conditions hold in every domain \(g\).
\begin{enumerate}[label=(\roman*),leftmargin=*,nosep]
\item The covariance matrix satisfies \(\lambda_{\min}(\boldsymbol{\Sigma}^{(g)})\ge c\) and \(\boldsymbol{X}^{(g)}\) is sub-Gaussian with \(\sup_{\lVert \boldsymbol{u} \rVert_2=1}\bigl\lVert \boldsymbol{u}\trans\boldsymbol{X}^{(g)} \bigr\rVert_{\psi_2}\le C\).
\item The error \(\epsilon^{(g)}\) has variance \(\sigma_{\epsilon}^{2,(g)}\ge c\) and is sub-Gaussian with \(\bigl\lVert \epsilon^{(g)} \bigr\rVert_{\psi_2}\le C\).
\item The regression coefficients satisfy \(\bigl\lVert \boldsymbol{\beta}^{(g)} \bigr\rVert_\infty\le C\).
\end{enumerate}
\end{condition}

\begin{condition}\label{cond.prediction}
Assume that the initial estimators satisfy
\begin{align*}
    \max_g
  \bigl\lVert \widehat{\boldsymbol{\beta}}^{(g)}-\boldsymbol{\beta}^{(g)} \bigr\rVert_{\boldsymbol{\Sigma}^{(g)}}
  &\vee\max_{g,j}
  \bigl\lVert \widehat{\boldsymbol{\gamma}}_j^{(g)}-\boldsymbol{\gamma}_j^{(g)} \bigr\rVert_{\boldsymbol{\Sigma}_{W,j}^{(g)}}
  =O_\Pp(a_n),\\
    \max_g\bigl\lVert \widehat{\boldsymbol\beta}^{(g)}-\boldsymbol\beta^{(g)} \bigr\rVert_1
  &\vee\max_{g,j}\bigl\lVert \widehat{\boldsymbol\gamma}_j^{(g)}-\boldsymbol\gamma_j^{(g)} \bigr\rVert_1
  =O_\Pp(\ell_n),
\end{align*}
\refstepcounter{equation}\label{eq.scaling}%
with \(a_n,\ell_n\to0\) and \(r_{\vartheta,n}:=\delta_n^2+\ell_n\delta_n+a_n^2=o(1/\sqrt{N\log p})\).\nobreak\hfill\textup{(\theequation)}
\end{condition}

\begin{condition}\label{cond.separation}
Assume that \(|\beta_j^{(k)}|\ge B_N\) for every \(j\in\cH_0\) and \(k\in\cA\setminus\cA_j^\star\).
Moreover,
\begin{equation}\label{eq.separation}
  \delta_n=o(\lambda_N),
  \quad
  \lambda_N=o(B_N),
  \quad \text{and} \quad
  b_N\sqrt{N\log p}=o(1).
\end{equation}
\end{condition}

\Needspace{3\baselineskip}
\begin{remark}
The assumptions on the covariates and errors in Condition~\ref{cond.model} are common in high-dimensional statistics.
Previous studies impose an upper bound on \(\Var(Y^{(g)})\) to control the inverse regression errors \citep[e.g.,][]{liu2014hypothesis,xia2018twosample}.
Condition~\ref{cond.prediction} instead controls the remainder in the expansion of \(\widehat{\vartheta}_j^{(g)}\) through direct bounds on the population prediction errors and the \(\ell_1\) coefficient errors, without requiring this uniform variance bound.

The initial estimators in Section~C.1 of the supplementary material can attain the rates in Condition~\ref{cond.prediction} with \(a_n\asymp\sqrt{s}\,\delta_n\) and \(\ell_n\asymp s\delta_n\), where \(s\) denotes the sparsity level.
At these rates, \eqref{eq.scaling} becomes \(s^2N(\log p)^3=o(n_{\min}^2)\), which reduces to \(s^2(\log p)^3=o(n_{\min})\) when the domain sample sizes are comparable.
In this setting, earlier sufficient conditions require \(s^3(\log p)^3=o(n_{\min})\) at the corresponding \(\ell_1\) and \(\ell_2\) rates \citep{liu2014hypothesis,xia2018twosample}.

Condition~\ref{cond.separation} separates source coefficients by magnitude on the target null coordinates to ensure consistent screening, while the bound on \(b_N\) ensures \eqref{eq.bias}.
The lower bound \(B_N\) may tend to zero as long as \(\lambda_N/B_N\to0\).
\end{remark}

\subsection{Asymptotic normality}

The following proposition gives a uniform error bound for \(\widehat{\vartheta}_j^{(k)}\) and establishes consistent recovery of the oracle source sets for the target null coordinates.

\begin{proposition}\label{prop.screening}
Under Conditions~\ref{cond.model} and \ref{cond.prediction},
\begin{equation}\label{eq.accuracy}
  \max_{k\in\cA}\max_{1\le j\le p}
  |\widehat{\vartheta}_j^{(k)}-\beta_j^{(k)}|
  =O_\Pp(\delta_n).
\end{equation}
If Condition~\ref{cond.separation} also holds, then
\begin{equation}\label{eq.recovery}
  \Pp\left(
    \widehat{\cA}_j=\cA_j^\star
    \text{ for every }j\in\cH_0
  \right)\rightarrow1.
\end{equation}
\end{proposition}

On the source recovery event in \eqref{eq.recovery}, the aggregated estimator satisfies
\begin{equation}\label{eq.aggregate}
  \widehat\vartheta_j^{\st}-\beta_j^{(0)}
  =
  \frac1{N_j^\star}
    \sum_{g\in\cG_j^\star}
    \sum_{i=1}^{n^{(g)}}\xi_{i,j}^{(g)}
  +D_j(\cA_j^\star)
  +R_j(\cA_j^\star),
  \quad \text{for } j\in\cH_0,
\end{equation}
where \(R_j(\cA_j^\star)\) is a remainder controlled by the following proposition.

\begin{proposition}\label{prop.expansion}
Under Conditions~\ref{cond.model} and \ref{cond.prediction},
\begin{equation}\label{eq.expansion}
  \max_g\max_{1\le j\le p}
  \left|
    \widehat\vartheta_j^{(g)}-\beta_j^{(g)}
    -\frac1{n^{(g)}}\sum_{i=1}^{n^{(g)}}\xi_{i,j}^{(g)}
  \right|
  =O_\Pp(r_{\vartheta,n}).
\end{equation}
Consequently, the remainder satisfies
\[
  \max_{j\in\cH_0}|R_j(\cA_j^\star)|
  =O_\Pp(r_{\vartheta,n}).
\]
Moreover, the variance estimators satisfy
\begin{equation}\label{eq.consistency}
  \max_g\max_{1\le j\le p}
  |\widehat{v}_j^{(g)}-v_j^{(g)}|
  =O_\Pp(r_{v,n}),
\end{equation}
where \(r_{v,n}=\delta_n+a_n+\ell_n\sqrt{\delta_n}\).
\end{proposition}

Together, Propositions~\ref{prop.screening} and \ref{prop.expansion} yield the following asymptotic normality result for the STAIR test statistic \(T_j\) under \(H_{0j}\).

\begin{theorem}\label{thm.normality}
Under Conditions~\ref{cond.model}--\ref{cond.separation}, for each fixed \(j\in\cH_0\), it holds that 
\[
  T_j
  =\frac{\sqrt{\widehat{N}_j}}{\sqrt{\widehat{v}_j}}
  \left(\widehat{\vartheta}_j^{\st}-\beta_j^{(0)}\right)
  \rightsquigarrow N(0,1).
\]
\end{theorem}

\subsection{FDR control}

Theorem~\ref{thm.normality} establishes asymptotic normality under each null hypothesis.
To control the FDR, we must also account for dependence among the test statistics across coordinates.
For \(j\in\cH_0\), let \(v_j^\star=(N_j^\star)^{-1}\sum_{g\in\cG_j^\star}n^{(g)}v_j^{(g)}\) and define the standardized leading term in \eqref{eq.aggregate} by
\[
  Z_j^\star
  =\frac1{\sqrt{N_j^\star v_j^\star}}
  \sum_{g\in\cG_j^\star}
  \sum_{i=1}^{n^{(g)}}\xi_{i,j}^{(g)}.
\]
For \(j,\ell\in\cH_0\), denote the correlation between \(Z_j^\star\) and \(Z_\ell^\star\) by
\[
  \rho_{j\ell}
  :=\Corr(Z_j^\star,Z_\ell^\star)
  =
  \frac{
    \sum_{g\in\cG_j^\star\cap\cG_\ell^\star}
    n^{(g)}\sigma_{\epsilon}^{2,(g)}\omega_{j\ell}^{(g)}
  }{
    \sqrt{N_j^\star v_j^\star N_\ell^\star v_\ell^\star}
  }.
\]
\begin{condition}\label{cond.dependence}
There exist constants \(c_0,\nu>0\) such that \(p_0\ge c_0p\) and \((\log p)^{4+\nu}=O(N_{\min}^\star)\), where \(N_{\min}^\star=\min_{j\in\cH_0}N_j^\star\).
\end{condition}

\begin{remark}
Under Condition~\ref{cond.model}, \(\lvert\rho_{j\ell}\rvert\le\rho_0<1\) for all distinct \(j,\ell\in\cH_0\), even when the two coordinates use different source domains for aggregation.
For every fixed \(\gamma>0\) and every \(j\in\cH_0\), the number of other null coordinates \(\ell\) with \(\lvert\rho_{j\ell}\rvert>(\log p)^{-2-\gamma}\) is bounded by \((\log p)^{4+2\gamma}\) up to a constant; see Lemma~A.6 in the supplementary material.
The sample size requirement in Condition~\ref{cond.dependence} controls the relative error of the normal tail approximation uniformly over null coordinates and the range of rejection thresholds.
The sharper bound on this approximation error relaxes the growth condition on \(p\), lowering the required exponent of \(\log p\) to \(4+\nu\) relative to previous work.
\end{remark}

To formulate a signal condition for the FDR and FDP limits, take any \(\Delta_N>0\) and define
\[
  \cH_{1,\Delta_N}
  =\left\{
    j\in\cH_1:
    \left|\lvert\beta_j^{(k)}\rvert-\lambda_N\right|\ge\Delta_N
    \text{ for every }k\in\cA
  \right\}.
\]
For each \(j\in\cH_{1,\Delta_N}\), the deterministic source set \(\cA_j^\circ=\{k\in\cA:|\beta_j^{(k)}|\le\lambda_N-\Delta_N\}\) satisfies
\begin{equation}\label{eq.alternatives}
  \max_{k\in\cA_j^\circ}|\beta_j^{(k)}|\le\lambda_N-\Delta_N
  \quad \text{and} \quad
  \min_{k\in\cA\setminus\cA_j^\circ}|\beta_j^{(k)}|\ge\lambda_N+\Delta_N.
\end{equation}
For each such \(j\), define \(N_j^\circ=N_j(\cA_j^\circ)\), \(\bar\beta_j^\circ=\bar\beta_j(\cA_j^\circ)\), and \(v_j^\circ=v_j(\cA_j^\circ)\) as the corresponding total sample size, aggregated coefficient, and variance.

\begin{condition}\label{cond.signal}
For some \(\Delta_N>0\) with \(\delta_n=o(\Delta_N)\) and constants \(\varepsilon,\eta>0\), the number of strong signals after aggregation satisfies
\[
  \sum_{j\in\cH_{1,\Delta_N}}
    \1\!\left\{
      \frac{\sqrt{N_j^\circ}\,\lvert\bar\beta_j^\circ\rvert}{\sqrt{v_j^\circ}}
      \ge(\sqrt{2}+\varepsilon)\sqrt{\log p}
    \right\}
  \ge\left(\frac{1}{\alpha\sqrt{\pi}}+\eta\right)\sqrt{\log p}.
\]
\end{condition}

\begin{remark}
For the alternatives counted in Condition~\ref{cond.signal}, the separation requirements ensure that screening consistently distinguishes sources in \(\cA_j^\circ\) from those outside it.

For these alternatives, the proportion with \(\lvert T_j\rvert\ge t_p\) tends to one in probability.
The lower bound on their number ensures enough rejections at \(t_p\) to make it feasible in \eqref{eq.threshold} with probability tending to one.
Under Conditions~\ref{cond.model}--\ref{cond.signal}, this feasibility, together with the uniform approximation to the null rejection counts over \([0,t_p]\), yields the FDR and FDP limits in \eqref{eq.fdp}.
With target data alone, this condition takes a form similar to that in the non-transfer setting \citep{liu2014hypothesis}.
\end{remark}

The following theorem establishes FDR control for STAIR and characterizes the asymptotic levels of the FDR and FDP when sufficiently many target signals are strong after aggregation.

\begin{theorem}\label{thm.fdr}
Under Conditions~\ref{cond.model}--\ref{cond.dependence}, the rejection set \(\widehat R\) from Algorithm~\ref{alg.stair} satisfies
\begin{equation}\label{eq.fdr}
  \limsup_{n_{\min}\to\infty}\operatorname{FDR}(\widehat R)
  \le\alpha\limsup_{n_{\min}\to\infty}\frac{p_0}{p}
  \le\alpha.
\end{equation}
If Condition~\ref{cond.signal} also holds, the set in \eqref{eq.threshold} is nonempty with probability tending to one, and
\begin{equation}\label{eq.fdp}
  \frac{\operatorname{FDR}(\widehat R)}{\alpha p_0/p}\rightarrow1
  \quad\text{and}\quad
  \frac{\operatorname{FDP}(\widehat R)}{\alpha p_0/p}\xrightarrow{\Pp}1.
\end{equation}
\end{theorem}

\subsection{Power improvement}

Having established FDR control for STAIR in Theorem~\ref{thm.fdr}, we now examine how transfer learning affects the detection of nonzero target coefficients.
Additional source observations may reduce the standard error, but differences between source and target coefficients can weaken the aggregated signal.
We therefore compare the signal strengths required for detection with and without transfer.
The following theorem gives the limiting distribution of \(T_j\) under the alternative and a sufficient condition for detection.

\Needspace{3\baselineskip}
\begin{theorem}\label{thm.power}
Under Conditions~\ref{cond.model} and \ref{cond.prediction}, if a fixed \(j\in\cH_1\) satisfies \eqref{eq.alternatives} for some \(\Delta_N>0\) with \(\delta_n=o(\Delta_N)\), then
\begin{equation}\label{eq.power}
  T_j-\frac{\sqrt{\widehat N_j}\,\bar{\beta}_j^\circ}
                {\sqrt{\widehat v_j}}
  \rightsquigarrow N(0,1).
\end{equation}
Moreover, the rejection probability satisfies \(\Pp(j\in\widehat R)\to1\) if
\begin{equation}\label{eq.detection}
  \frac{\sqrt{N_j^\circ}\,|\bar{\beta}_j^\circ|}
       {\sqrt{v_j^\circ}}
  -\sqrt{2\log p}\rightarrow\infty.
\end{equation}
\end{theorem}

To assess the potential power improvement, we compare the standardized signal after transfer with that based on the target data alone.
Define \(\mu_j^\circ=\sqrt{N_j^\circ}\,\bar\beta_j^\circ/\sqrt{v_j^\circ}\) and \(\mu_j^{(0)}=\sqrt{n^{(0)}}\,\beta_j^{(0)}/\sqrt{v_j^{(0)}}\).
Since rejection is based on \(|T_j|\), transfer can strengthen the signal when \(|\mu_j^\circ|>|\mu_j^{(0)}|\).

\begin{remark}
Let \(a_j^\circ=\bar\beta_j^\circ/\beta_j^{(0)}\) measure how aggregation changes the target signal.
When \(a_j^\circ\ne0\), the sufficient detection scales are of orders \(\sqrt{v_j^{(0)}\log p/n^{(0)}}\) without aggregation and \(|a_j^\circ|^{-1}\sqrt{v_j^\circ\log p/N_j^\circ}\) with aggregation.
If the selected source coefficients are close to the target coefficient in relative terms, then \(a_j^\circ\approx1\), and Condition~\ref{cond.model} gives scales of orders \(\sqrt{\log p/n^{(0)}}\) and \(\sqrt{\log p/N_j^\circ}\).

Screening may exclude sources with large coefficients even when they are close to the target coefficient, since selected source coefficients must have magnitudes below \(\lambda_N\) with the separation in \eqref{eq.alternatives}.
However, Condition~\ref{cond.separation} implies \(\sqrt{\log p/n^{(0)}}\le\delta_n=o(\lambda_N)\), so the screening threshold exceeds the detection scale based on the target sample.
Consequently, if every source at coordinate \(j\) is excluded with probability tending to one, STAIR uses only the target sample and still rejects \(H_{0j}\) with probability tending to one when \(|\beta_j^{(0)}|\) is comparable to \(\lambda_N\) or larger.
\end{remark}

\section{Simulation}\label{sec.simulation}

In this section, we investigate the numerical performance of STAIR at the nominal level \(\alpha=0.1\).
We compare it with the transfer knockoff procedure \citep{li2022knockoffs} (denoted by \texttt{Knockoff}) and a variant of \citet{zhu2026knowledge} for linear models without privacy constraints (denoted by \texttt{\(e\)-BH}).
We also include STAIR without transfer (denoted by \texttt{NaiveIR}) as a benchmark.
To assess the effect of source screening when coefficients differ across domains, we additionally consider aggregation without screening (denoted by \texttt{Unscreened}).
We compare the FDR and power of these approaches in two settings: one with identical source and target coefficients and one with differences between them.
Further implementation details are provided in Section~C.3 of the supplementary material.

\subsection{Implementation details}
In both simulation settings, we use \(p=600\) covariates, with \(n^{(0)}=500\) observations in the target domain and \(n^{(k)}=500\) in each source domain.
We generate data from model \eqref{eq.model}, with independent covariates \(\boldsymbol{X}_i^{(g)}\sim N_p(\boldsymbol{0},\boldsymbol{\Sigma}^{(g)})\) and errors \(\epsilon_i^{(g)}\sim N(0,\sigma_\epsilon^{2,(g)})\).
The covariance matrix satisfies \((\boldsymbol{\Sigma}^{(g)})_{j\ell}=(\rho^{(g)})^{|j-\ell|}\), and we use \(\rho^{(g)}=0.3\) and \(\sigma_\epsilon^{(g)}=1\) in the simulation.
In the target domain, the support of the regression coefficient vector is sampled uniformly from subsets of size \(s=20\), with ten positive and ten negative coefficients of magnitude \(a\).
The source coefficients depend on the simulation setting and are specified below.

We implement the methods as follows.
STAIR uses the initial estimators described in Section~C.1 and the screening threshold \(\lambda_N=2\sqrt{\log p/n_{\min}}\).
\texttt{Knockoff} uses Gaussian model-X knockoffs \citep{candes2018knockoffs}, incorporating source information through the penalty weights of \citet{li2022knockoffs}.
Although \citet{li2022knockoffs} use the true covariance to construct knockoff variables in their simulations, we estimate the covariance by graphical Lasso, following \citet{candes2018knockoffs}, for a fair comparison.
For \texttt{\(e\)-BH}, we specialize the method of \citet{zhu2026knowledge} to linear regression by setting the nonparametric component to zero, removing the added privacy noise, and selecting transferable sources using the method of \citet{tian2023transferglm}.

We conduct \(B=500\) Monte Carlo repetitions for each setting below.
Let \(V_b\), \(S_b\), and \(R_b\) denote the numbers of false, correct, and total rejections in repetition \(b\), respectively.
We then evaluate performance using
\[
  \widehat{\operatorname{FDR}}
  =\frac1B\sum_{b=1}^B\frac{V_b}{R_b\vee1}
  \quad \text{and} \quad
  \widehat{\operatorname{power}}
  =\frac1B\sum_{b=1}^B\frac{S_b}{s}.
\]

\subsection{Simulation results}

We first examine the potential power improvement from transfer learning in an ideal setting where \(\boldsymbol{\beta}^{(k)}=\boldsymbol{\beta}^{(0)}\) for all \(k\in\cA\).
With \(M=2\) source domains, we vary \(a\) from \(0.02\) to \(0.16\) to cover both weak and strong signals.

\begin{figure}[H]
\centering
\renewcommand{\baselinestretch}{1}
\captionsetup{font=small}
\includegraphics[width=0.95\textwidth]{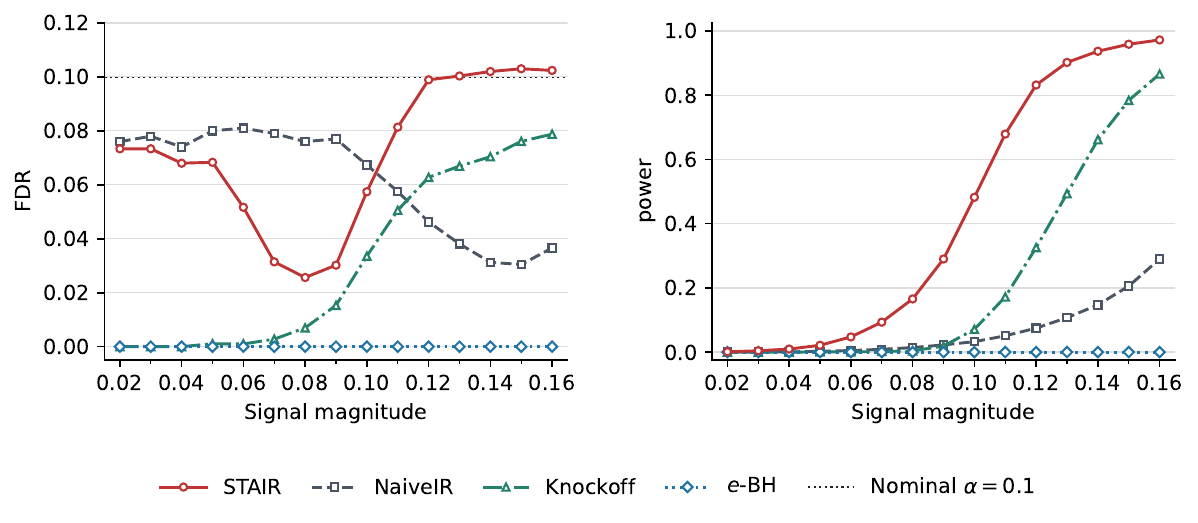}
\caption{FDR and power as signal magnitude varies.}
\label{fig.signal}
\end{figure}

Here, \texttt{NaiveIR} provides a benchmark without transfer learning.
As shown in Figure~\ref{fig.signal}, both STAIR and \texttt{Knockoff} guarantee FDR below or close to the nominal level.
STAIR has the highest power across the signal range considered, and its improvement over \texttt{NaiveIR} illustrates the benefit of transfer learning.
As the signal becomes stronger, \texttt{Knockoff} also achieves higher power than \texttt{NaiveIR}, although its power remains lower than that of STAIR.
In contrast, \texttt{\(e\)-BH} is conservative in this setting and makes no rejections across the entire signal range.
Figure~\ref{fig.signal} also shows that the FDR of STAIR first decreases and then increases as the signal becomes stronger.
This pattern is related to the switch between the two threshold rules in Algorithm~\ref{alg.stair}.
When the signals are weak, the procedure mainly uses the conservative threshold.
As the signals become stronger, more true signals are detected while false discoveries remain few, so the FDR decreases.
For much stronger signals, however, the procedure more often switches to the lower threshold in \eqref{eq.threshold}, allowing more false discoveries and increasing the FDR toward the nominal level.

We next evaluate the performance of these procedures when source coefficients differ from target coefficients.
We use \(M=5\) source domains and \(a=0.10\).
Let \(L\in\{0,1,2,3,4,5\}\) denote the number of sources whose coefficients equal \(\boldsymbol{\beta}^{(0)}\).
For each remaining source \(k\), we independently select ten of the twenty coordinates with \(\beta_j^{(0)}\ne 0\).
We set \(\beta_j^{(k)}=0.5\beta_j^{(0)}\) for the selected coordinates and \(\beta_j^{(k)}=\beta_j^{(0)}\) for the other ten.
Among the target null coordinates, we randomly choose a set of 20 coordinates for the remaining sources.
We independently assign each of these coordinates a sign of \(+1\) or \(-1\) with equal probability.
For each of these sources, we independently select ten coordinates from this set and set their coefficient magnitudes to \(B_N=1\), while the other ten have magnitude \(b_N=0.1/(\sqrt N\log p)\), where \(N=\sum_{g\in\cG}n^{(g)}=3000\).

\begin{figure}[H]
\centering
\renewcommand{\baselinestretch}{1}
\captionsetup{font=small}
\includegraphics[width=0.90\textwidth,trim=0 12bp 0 4bp,clip]{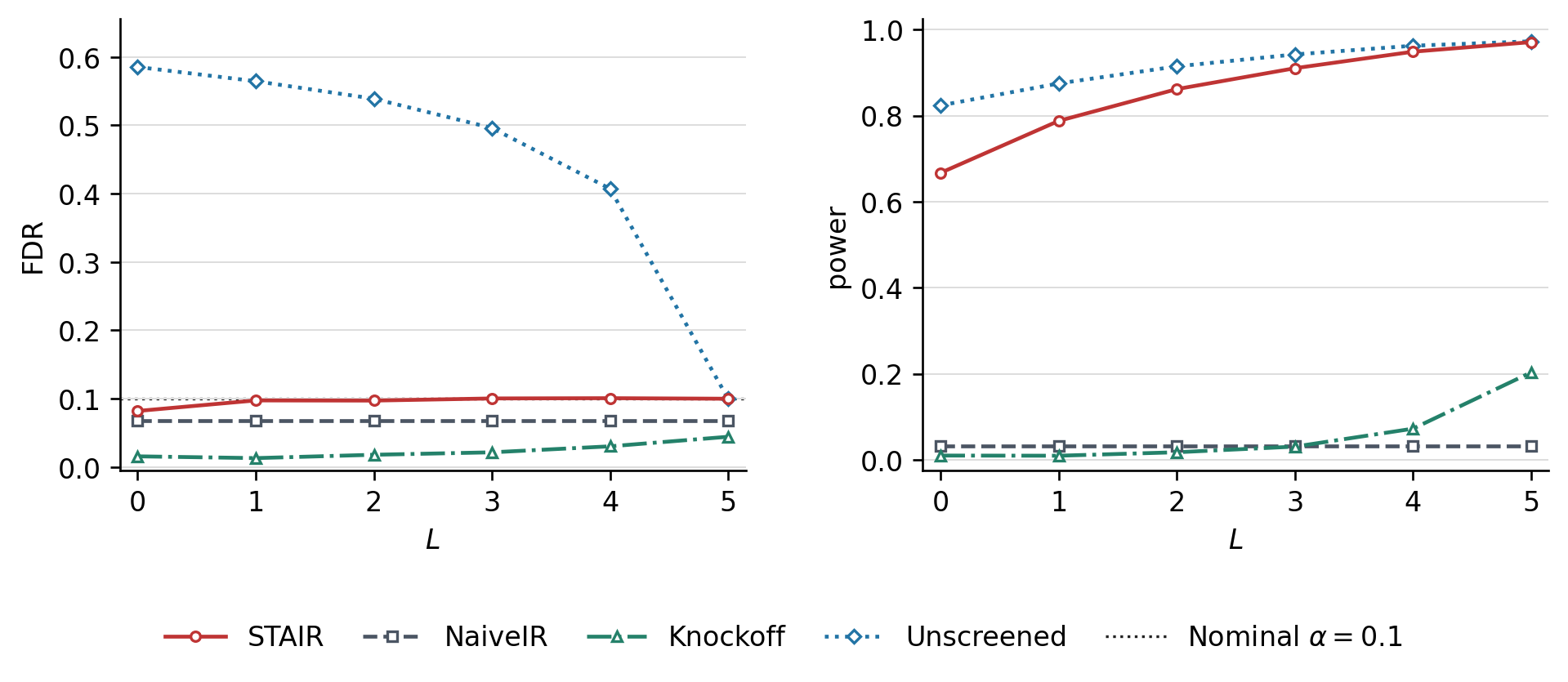}
\caption{FDR and power under differences between source and target coefficients.}
\label{fig.quality}
\end{figure}

Figure~\ref{fig.quality} shows that STAIR has FDR below or close to the nominal level across all values of \(L\), and its power increases as \(L\) grows.
As \(L\) increases, fewer sources reduce the signal magnitudes, so transfer can produce stronger signals and higher power.
Even when \(L=0\), STAIR has substantially higher power than \texttt{NaiveIR}, since each source still provides useful information despite having coefficients that differ considerably from the target coefficients.
We also observe that, without screening, the FDR of \texttt{Unscreened} significantly exceeds the nominal level when \(L<5\).
In contrast, screening excludes large source coefficients on target null coordinates to avoid this FDR inflation for STAIR.
This comparison illustrates the role of screening when sources are useful for some coordinates but not for others.
In addition, \texttt{Knockoff} controls the FDR but remains conservative, with substantially lower power than STAIR.
This behavior is consistent with the results in Figure~\ref{fig.signal}.

\section{Real data analysis}\label{sec.application}

To complement the simulations, we illustrate the proposed STAIR procedure using gene expression data from The Cancer Genome Atlas (TCGA), which provides comprehensive molecular and clinical data across 33 types of cancer.
The analysis focuses on relationships among gene expression levels in a type of lung cancer called lung adenocarcinoma (LUAD).
The gene EGFR is of particular interest because certain mutations in this gene can contribute to the development of LUAD \citep{tcga2014lung}.
We therefore use its expression level as the response in a linear regression model and the expression levels of the other selected genes as covariates.
Our goal is to identify genes whose expression is linearly associated with EGFR while controlling false discoveries.

We obtain gene expression data for 515 patients with LUAD from the publicly accessible UCSC Xena platform \citep{goldman2020xena}.
In this analysis, the covariate dimension is \(p=1000\).
Given the large number of gene covariates relative to the LUAD sample size, we use transfer learning to borrow information from patients with other cancers to make more discoveries.
We consider two source domains from the same platform, comprising 502 patients with lung squamous cell carcinoma (LUSC) and 1097 patients with breast invasive carcinoma (BRCA).
To examine the additional discoveries obtained through transfer, we compare STAIR with \texttt{NaiveIR} and \texttt{Knockoff} at the nominal level \(\alpha=0.1\).
Additional preprocessing and implementation details are provided in Section~D of the supplementary material.

\begin{table}[htbp]
\centering
\captionsetup{position=bottom,belowskip=-2em}
\begin{tabular*}{0.8\textwidth}{@{\extracolsep{\fill}}lccc@{}}
\toprule
Method & \texttt{Knockoff} & \texttt{NaiveIR} & STAIR \\
\midrule
Discoveries & 6 & 37 & 46 \\
\bottomrule
\end{tabular*}
\caption{Discoveries in the expression analysis at nominal level \(\alpha=0.1\).}
\label{tab.discoveries}
\end{table}

Table~\ref{tab.discoveries} shows that STAIR yields more discoveries.
Among these additional discoveries, genes S100A8, GPR115, and FBN2 have more significant biological support for their roles in lung cancer.
For S100A8, \citet{biswas2022targeting} find that lowering its expression can reduce the ability of lung cancer cells with EGFR mutations to form tumours in the brains of mice.
\citet{wang2020gpr115} also report that reducing GPR115 expression can slow the multiplication of cultured LUAD cells and limit their movement and ability to cross barriers resembling surrounding tissue.
This suggests that GPR115 may contribute to the growth and invasive behavior of LUAD cells.
Similar effects are observed after reducing FBN2 expression in cultured lung cancer cells \citep{hong2020fibrillin}.
Together, these studies support the biological relevance of the additional discoveries from STAIR.

These results illustrate the potential benefit of transfer learning in identifying additional candidate genes beyond those detected using the target data alone.
However, statistical significance does not ensure that every discovery has sufficient experimental support and a clear biological interpretation.
The statistical findings can therefore inform further experimental validation and biological investigation.

\section{Discussion}\label{sec.discussion}

In this paper, we show that STAIR controls the FDR asymptotically and can improve power over testing with target data alone.
A question for future research is whether transfer across domains both before and after bias correction can support valid multiple testing.
Some methods first borrow information from source domains to jointly estimate the regression coefficients and then apply a bias correction \citep[e.g.,][]{li2022transfer,tian2023transferglm}.
The more accurate initial estimators obtained in this way can yield a smaller remainder in the expansion of the debiased estimator.
By comparison, STAIR applies bias correction separately in each domain and then aggregates the selected estimators.
When the selected source coefficients are close to the target coefficients, aggregation can reduce the standard error, making a nonzero target coefficient easier to detect.
For illustration, fix a set \(\cS_j\) of selected sources and suppose that \(\beta_j^{(g)}=\beta_j^{(0)}\) for every \(g\in\cS_j\), so that \(\bar\beta_j(\cS_j)=\beta_j^{(0)}\).
To see how the two approaches differ, we consider the following simplified test statistics
\[
  \begin{aligned}
    T_j^{\mathrm{init}}
    &\approx \sqrt{\frac{n^{(0)}}{v_j^{(0)}}}\,\beta_j^{(0)}
       + \sqrt{\frac{n^{(0)}}{v_j^{(0)}}}\,r_j^{\mathrm{init}}
       + Z_j,\\
    T_j^{\st}
    &\approx \sqrt{\frac{N_j(\cS_j)}{v_j(\cS_j)}}\,\beta_j^{(0)}
       + \sqrt{\frac{N_j(\cS_j)}{v_j(\cS_j)}}\,R_j(\cS_j)
       + Z_j,
  \end{aligned}
\]
where \(Z_j\sim N(0,1)\), \(r_j^{\mathrm{init}}\) is the estimation remainder with transfer in the initial regressions, and \(R_j(\cS_j)\) is the remainder after aggregation in STAIR.
Transfer in the initial regression can reduce \(r_j^{\mathrm{init}}\) relative to the target standard error, making it easier to ensure that the bias is negligible at the rejection thresholds and thus improving the normal approximation under the null.
When aggregation reduces the standard error, the same nonzero target coefficient has a larger standardized magnitude, which can increase the power provided that \(R_j(\cS_j)\) remains negligible after standardization.
These two approaches could complement each other if more accurate initial estimators keep the remainder negligible even as aggregation reduces the standard error.
Whether transfer learning methods can achieve both advantages remains a question for further study.

\begingroup
\renewcommand{\bibfont}{\normalsize}
\setlength{\bibsep}{1pt}

\endgroup

\end{document}